\documentclass[aps,prl,reprint,superscriptaddress,
nofootinbib,nobibnotes]{revtex4-2}
\usepackage{amsmath,amssymb,mathtools,bm,booktabs,array}
\usepackage{microtype}
\usepackage{xcolor}
\usepackage[colorlinks=true,urlcolor=blue!45!black,citecolor=blue!45!black,linkcolor=blue!45!black]{hyperref}

\newcommand{\ii}{\mathrm{i}}
\newcommand{\ZZ}{\mathbb Z}

\newcommand{\cofirst}{%
  \thanks{All three authors share first authorship and are listed
  alphabetically by surname.\\
  X.C.\ \href{mailto:xiaochuan.cheng@univ.ox.ac.uk}
  {\texttt{xiaochuan.cheng@univ.ox.ac.uk}}\\
  J.W.\ \href{mailto:jw@lims.ac.uk}
  {\texttt{jw@lims.ac.uk}}\\
  H.W.\ \href{mailto:hw625@cam.ac.uk}
  {\texttt{hw625@cam.ac.uk}}}}

\begin{document}
\title{The Full Diagonal Clifford Hierarchy for Any Prime-Dimensional Qudit from Cyclotomic Quantum Double Codes}

\author{Xiaochuan Cheng}
\cofirst
\affiliation{University College, University of Oxford,
Oxford OX1 4BH, United Kingdom}
\affiliation{London Institute for Mathematical Sciences,
Royal Institution, London W1S 4BS, United Kingdom}

\author{Juven Wang}
\cofirst
\affiliation{London Institute for Mathematical Sciences,
Royal Institution, London W1S 4BS, United Kingdom}

\author{Haiqi Wu}
\cofirst
\affiliation{Department of Computer Science and Technology,
University of Cambridge, Cambridge CB3 0FD, United Kingdom}

%\affiliation{Center of Mathematical Sciences and Applications, Harvard University, Cambridge, Massachusetts 02138, USA}

%\date{29 December 2026}

\begin{abstract}

We realize the full diagonal Clifford hierarchy of a single logical qudit of arbitrary prime dimension $p$ using a family
of two-dimensional quantum double codes.
Our construction is based on a cyclotomic family of finite
$p$-groups $G_{p,r}$, indexed by an integer $r \geq 1$,
and encodes a logical qudit on a triangular patch with
three gapped boundaries.
The cyclotomic structure enables independent control of
the $p-1$ relative phases in increments of $2\pi/p^r$
through local operations along a single boundary,
realizing all diagonal gates through level $r(p-1)$
of the Clifford hierarchy.
By coupling a symmetry-protected topological (SPT) layer
on a spatial slice to the bulk gauge field and incorporating
compatible boundary counterterms, we extend the accessible
diagonal hierarchy by exactly one level within the same code.
All these logical gates are implemented by geometrically
local, constant-depth circuits in two spatial dimensions. Varying $r$ realizes every diagonal gate at any finite level of the hierarchy.

\end{abstract}
\maketitle
\textit{Introduction ---} The Clifford hierarchy plays a key role in universal quantum computation. At each level of the Clifford hierarchy, the diagonal gates on a qubit are powers of a single phase rotation, up to a global phase~\cite{GottesmanChuang1999,Cui2017}.
For a qutrit, the nine diagonal Clifford gates take the form
$\operatorname{diag}(1,\omega^a,\omega^b)$, where
$\omega=e^{2\pi \ii/3}$ and $a,b\in\mathbb Z_3$~\cite{HowardVala2012,Cui2017}. Each has order at most three, so no single gate generates all nine. The challenge for qudits is to achieve both fine phase resolution and independent control of the relative phases.

The extra levels available in trapped-ion qudit processors~\cite{Ringbauer2022} can simplify quantum circuits~\cite{Lanyon2009,Gokhale2019}.
At the logical level, qudit Reed--Muller and color codes admit transversal non-Clifford gates~\cite{Campbell2012,Campbell2014,Watson2015}. For two-dimensional topological Pauli stabilizer codes with sufficiently large code distance, however, the Bravyi--K\"onig theorem restricts logical gates implemented by geometrically local constant-depth circuits to the Clifford group~\cite{BravyiKonig2013}.

Surface-code protocols obtain non-Clifford gates by injecting distilled magic states~\cite{BravyiKitaev2005,Litinski2019} or by coupling to non-Abelian topological orders~\cite{Sajith2026,HuangHybrid2025,Manjunath2026}. In two-dimensional Clifford stabilizer codes, gauge theory automorphisms yield transversal logical $T$ and controlled-$S$
gates on qubits~\cite{Kobayashi2025} and fourth-level gates on qudits~\cite{HsinKobayashi2026}.
Warman and Sch\"afer-Nameki used symmetry-protected topological (SPT) layers to realize qubit phase rotations at arbitrarily high levels in dihedral quantum doubles~\cite{Warman2025}.
While this work was in progress, Li et al. independently introduced irrep surface codes that can be tailored to realize prescribed finite groups of logical gates~\cite{Li2026}. Our approach addresses a complementary question. For a fixed quantum double code with given gapped boundaries, which logical phases can be generated along a single boundary, and how much additional computational power can be supplied by an SPT layer spanning the bulk?

\textit{Main results ---} In this Letter, we realize the full diagonal Clifford hierarchy for a single logical qudit of any prime dimension $p$. For each integer $r\geq1$, we encode the
qudit in a cyclotomic quantum double $D(G_{p,r})$ on a triangular
patch with three gapped boundary segments.

Consider the holonomy $h_m$ along one segment in the logical
basis state $|m\rangle_L$, with $m=0,\ldots,p-1$. The cyclotomic structure ensures that $h_1,\ldots,h_{p-1}$ form a basis of the
boundary subgroup $A\simeq(\mathbb Z_{p^r})^{p-1}$ over $\mathbb Z_{p^r}$.
Since $h_m$ is the ordered product of edge variables, applying
$|g\rangle\mapsto\chi(g)|g\rangle$ to each edge of this segment
in parallel multiplies $|m\rangle_L$ by $\chi(h_m)$. Choosing the
character $\chi$ thus sets all $p-1$ relative phases independently in steps of $2\pi/p^r$.
Writing $\mathcal C_k^{\mathrm{diag}}$ for the diagonal gates through level $k$ modulo global phases~\cite{Cui2017}, we find that boundary characters generate exactly
\begin{equation}
    \mathcal B_r = \mathcal C_{r(p-1)}^{\mathrm{diag}}
    \simeq (\mathbb Z_{p^r})^{p-1} .
    \label{eq:boundary_result}
\end{equation}

We next couple an SPT layer on a spatial slice to the bulk gauge field~\cite{Yoshida2015,HsinEtAl2024,Warman2025}. Gauge invariance requires its $2$-cocycle to restrict to a coboundary on each boundary subgroup. For the trivial cocycle, the allowed boundary counterterms are precisely characters. A nontrivial cocycle with compatible counterterms gives a $p$th root of a boundary gate of maximal order,
\begin{equation}
    U_{\mathrm{SPT}} |m\rangle_L
    = e^{-2\pi \ii m/p^{r+1}} |m\rangle_L .
    \label{eq:spt_gate}
\end{equation}
We prove that every compatible SPT-decorated wall acts as a boundary gate times a power of $U_{\mathrm{SPT}}$. Thus the group
$\mathcal W_r$ of all such gates satisfies
\begin{equation}
    \mathcal W_r
    = \langle \mathcal B_r,U_{\mathrm{SPT}}\rangle
    = \mathcal C_{r(p-1)+1}^{\mathrm{diag}} .
    \label{eq:wall_result}
\end{equation}
At fixed $r$, the SPT layer enlarges the gate group by a factor of $p$ and adds exactly one hierarchy level. For $p=3$ and $r=1$,
the nine diagonal Clifford gates on the boundary and $U_{\mathrm{SPT}}$ generate all 27 diagonal gates through level three. All circuits are geometrically local and have depth
independent of the lattice size. For any target diagonal gate in the hierarchy, choosing $r$ sufficiently large allows us to implement it on a single boundary.

On a regular triangular patch with $L$ edges per side, the code distance is $d=L$ in edge registers (see Sec.~S2 of the Supplemental Material). At fixed $p$ and $r$, all these logical gates require
at most two layers of geometrically local gates, independent of $L$.
Detailed proofs and further results, including Y-shaped ribbon
representatives of the logical Pauli operators and an analysis of the
Clifford gates of the code, are given in Ref.~\cite{WuChengWang}.

\textit{Cyclotomic quantum double codes ---}
 We consider the $(2+1)$-dimensional Kitaev quantum double model $D(G)$ associated with a finite group $G$ on a triangular patch with three gapped boundaries $K_i\leq G$, $i=1,2,3$, and trivial boundary
cocycles~\cite{Kitaev2003,Beigi:2010htr-1006.5479,Warman2025}.
Each bulk edge carries a Hilbert space $\mathbb{C}[G]$, while the edges along the $i$th boundary are restricted to $\mathbb{C}[K_i]$. The Hamiltonian consists of commuting vertex and plaquette projectors,
\begin{equation}
    H=-\sum_v A_v-\sum_f B_f,
    \label{eq:Hamiltonian}
\end{equation}
where $A_v$ is a gauge transformation and $B_f$
enforces flatness of the gauge field. The allowed gauge transformations take values in $G$
in the bulk, $K_i$ along the $i$th boundary, and
$K_i\cap K_j$ at the corner joining two boundaries.

We choose the boundary subgroups to have pairwise trivial intersections, $K_i\cap K_j=\{1_G\}$ for $i\neq j$. Consequently, the boundary holonomies $g_i\in K_i$, defined as the ordered products of edge variables along the corresponding boundary segments, are gauge invariant.
With the orientations shown in Fig.~1, flatness
requires
\begin{equation}
    g_1g_2=g_3,\qquad g_i\in K_i.
    \label{eq:flatness}
\end{equation}
On a simply connected patch, each admissible triple $(g_1,g_2,g_3)$ uniquely specifies a gauge equivalence class of flat configurations. The equal-weight superpositions over these classes form an orthonormal basis of the ground-state space.

Our goal is therefore to identify a family of groups and boundary conditions for which
Eq.~\eqref{eq:flatness} admits exactly $p$ solutions, while allowing independent control of the $p-1$ logical relative phases through a single boundary.

Consider the cyclotomic family of finite groups $G_{p,r}$. Let $p$ be a prime, $r\geq 1$ an integer, and $R=\mathbb{Z}_{p^r}$. Consider the quotient ring
\begin{equation}
    A_{p,r}=R[x]/(\Phi_p(x)),
    \label{eq:cyclotomic_ring}
\end{equation}
where $\Phi_p(x)=1+x+\cdots+x^{p-1}$ is the $p$th cyclotomic polynomial. Denoting the image of $x$ in $A_{p,r}$ by $\sigma$, we have
\begin{equation}
    1+\sigma+\cdots+\sigma^{p-1}=0,
    \qquad \sigma^p=1.
    \label{eq:cyclotomic_relation}
\end{equation}
As an additive group,
$A_{p,r}\simeq(\mathbb{Z}_{p^r})^{p-1}$.
Multiplication by $\sigma$ defines an action of
$\mathbb{Z}_p$ on $A_{p,r}$, giving rise to the
semidirect product
\begin{equation}
    G_{p,r}=A_{p,r}\rtimes_{\sigma}\mathbb{Z}_p,
    \label{eq:cyclotomic_group}
\end{equation}
with multiplication rule
\begin{equation}
    (a,i)(b,j)=(a+\sigma^i b,i+j),
    \label{eq:group_multiplication}
\end{equation}
where $a,b\in A_{p,r}$ and $i,j\in\mathbb{Z}_p$.
The resulting group has order $p^{r(p-1)+1}$.
For $p=2$, this construction recovers the dihedral
family underlying the qubit phase gates
of Ref.~\cite{Warman2025}.

For brevity, we write $A=A_{p,r}$ and $G=G_{p,r}$.
Define two elements $s=(0,1)$ and $t=(1,1)$ of $G$,
and introduce
\begin{equation}
    h_m=\sum_{j=0}^{m-1}\sigma^j,
    \qquad h_0=0.
    \label{eq:holonomy_basis}
\end{equation}
It follows from Eq.~\eqref{eq:group_multiplication}
that
\begin{equation}
    s^m=(0,m),\qquad t^m=(h_m,m).
\end{equation}
In particular, the cyclotomic relation
\eqref{eq:cyclotomic_relation} implies $h_p=0$
and hence $s^p=t^p=1_G$.

We choose the three gapped boundaries to be
\begin{equation}
    K_1=\langle t\rangle,\qquad
    K_2=\langle s\rangle,\qquad
    K_3=A,
    \label{eq:boundary_subgroups}
\end{equation}
where $A$ is identified with the normal subgroup
$A\times\{0\}$ of $G$.
Since $h_m\neq 0$ for $1\leq m\leq p-1$, these
subgroups have pairwise trivial intersections.

Writing $g_1=t^m$ and $g_2=s^n$, the flatness
condition in Eq.~\eqref{eq:flatness} requires
\begin{equation}
    g_1g_2=t^m s^n=(h_m,m+n)\in A,
\end{equation}
which fixes $n=-m\pmod p$. The admissible boundary
holonomies are therefore precisely
\begin{equation}
    (g_1,g_2,g_3)=(t^m,s^{-m},h_m),
    \quad m\in\mathbb{Z}_p.
    \label{eq:logical_sectors}
\end{equation}
Each triple specifies a distinct gauge equivalence
class $\mathcal{O}_m$ of flat configurations.
The corresponding logical basis states are
\begin{equation}
    |m\rangle_L=
    \frac{1}{\sqrt{|\mathcal{O}_m|}}
    \sum_{c\in\mathcal{O}_m}|c\rangle.
    \label{eq:logical_basis}
\end{equation}
The ground-state degeneracy is thus exactly $p$,
encoding a single logical qudit of prime dimension.
\begin{figure*}[t]
    \centering
    \includegraphics[width=0.92\textwidth]{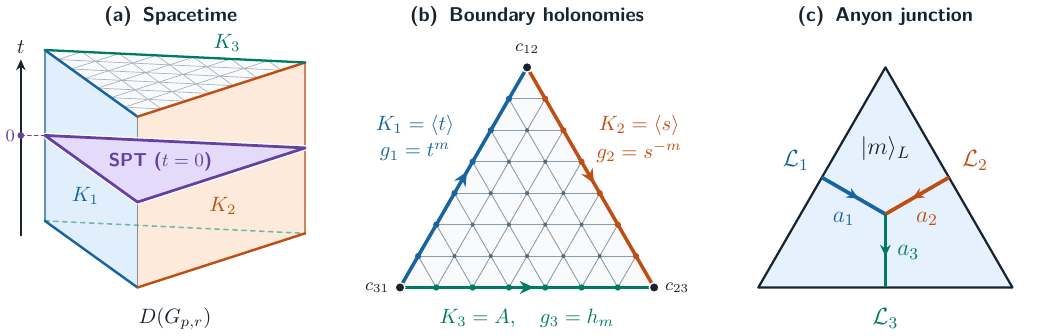}
    \caption{
Logical encoding in the cyclotomic quantum double.
(a) An SPT layer inserted at $t=0$.
(b) The triangular patch with three gapped boundaries
and oriented boundary holonomies satisfying $g_1g_2=g_3$.
(c) The corresponding anyon junction, where magnetic
anyons $a_i=([g_i],\mathbf{1})$ terminate on the
respective boundaries $\mathcal{L}_i$ and fuse
according to $a_1\otimes a_2\supseteq a_3$.
}
    \label{fig:encoding}
\end{figure*}

\textit{Logical gates from boundary characters ---}
The essential feature of the cyclotomic construction
is that the nonzero boundary holonomies
$h_1,\ldots,h_{p-1}$ form an $R$-basis of $A$.
Indeed, since
\begin{equation}
    h_{m+1}-h_m=\sigma^m,
\end{equation}
the transformation between $\{h_1,\ldots,h_{p-1}\}$
and the standard basis
$\{1,\sigma,\ldots,\sigma^{p-2}\}$ is unitriangular.
Consequently, the values of a character
$\chi:A\rightarrow U(1)$ on these holonomies can
be chosen independently among the $p^r$th roots
of unity.

\textit{SPT-decorated domain walls ---}%
Consider the boundary gate
$V|m\rangle_L=\zeta^{-m}|m\rangle_L$,
where $\zeta=e^{2\pi \ii/p^r}$. Its order is $p^r$, the largest
possible in $\mathcal B_r$. Hence $V$ has no $p$th root in
$\mathcal B_r$. We realize such a root on the same patch by
coupling a $G$-SPT layer on a spatial slice
[Fig.~\ref{fig:encoding}(a)] to the dynamical gauge field
of the code~\cite{Yoshida2015,Warman2025}.

A normalized cocycle $\alpha\in Z^2(G,U(1))$ assigns each
triangle a phase $\alpha(g,h)^{\pm1}$, where $g,h$ are
successive edge labels and the sign is set by the orientation.
On an open patch, a gauge transformation can leave a residual
phase along the boundary. To cancel it, we introduce edge
counterterms $\beta_i:K_i\to U(1)$ satisfying
\begin{equation}
    (\delta\beta_i)(g,h)
    =\frac{\beta_i(g)\beta_i(h)}{\beta_i(gh)}
    =\alpha(g,h),\quad g,h\in K_i .
    \label{eq:wall_compatibility}
\end{equation}
For $\alpha=1$, this condition recovers the boundary
characters. All triangle and edge gates are diagonal and
local, so they can be scheduled in constant depth on a
lattice of bounded coordination.

For a flat gauge field, the cocycle identity permits
retriangulation of the interior, and
Eq.~\eqref{eq:wall_compatibility} lets us merge the edges
of each boundary segment. The patch thus reduces to a single
triangle. With the orientations in Fig.~\ref{fig:encoding}(b),
every configuration in $|m\rangle_L$ acquires the same phase
\begin{equation}
    \Phi(m)=
    \frac{\alpha(t^m,s^{-m})\,\beta_3(h_m)}
         {\beta_1(t^m)\,\beta_2(s^{-m})}.
    \label{eq:wall_phase}
\end{equation}

We choose a cocycle that records a carry in addition modulo
$p$ along $K_1$. Write $b=\sum_{k=0}^{p-2}b_k\sigma^k\in A$
and set $b_{p-1}=0$. For $0\leq i<p$, take
\begin{equation}
    \alpha\bigl((a,i),(b,j)\bigr)
    =\zeta^{b_{p-1-i}} .
    \label{eq:wall_cocycle}
\end{equation}
We derive this representative from a central extension of
$G_{p,r}$ in the Supplemental Material.
Since $t^v=(h_v,v)$ and
$h_v=\sum_{k=0}^{v-1}\sigma^k$,
the coefficient of $\sigma^{p-1-u}$ in $h_v$ is one
precisely when $u+v\geq p$. Thus
\begin{equation}
    \alpha(t^u,t^v)=\zeta^{\lfloor(u+v)/p\rfloor},
    \qquad 0\leq u,v<p .
    \label{eq:wall_carry}
\end{equation}
When we multiply Eq.~\eqref{eq:wall_compatibility} over
the pairs $(t^u,t)$, the boundary factors telescope and
exactly one carry occurs,
\begin{equation}
    \beta_1(t)^p
    =\prod_{u=0}^{p-1}\alpha(t^u,t)=\zeta .
    \label{eq:wall_root}
\end{equation}
Thus, in this representative, the triangle phases have order
at most $p^r$, yet gauge invariance requires a boundary phase
of order $p^{r+1}$.

Let $q=e^{2\pi \ii/p^{r+1}}$. Since $q^p=\zeta$,
$\beta_1(t^u)=q^u$ solves Eq.~\eqref{eq:wall_compatibility}
for $0\leq u<p$. The cocycle is unity on $K_2$ and $K_3$,
so we choose $\beta_2=\beta_3=1$. Using
$\alpha(t^m,s^{-m})=1$ in Eq.~\eqref{eq:wall_phase}, we find
\begin{equation}
    U_{\mathrm{SPT}}|m\rangle_L=q^{-m}|m\rangle_L,
    \qquad U_{\mathrm{SPT}}^p=V .
    \label{eq:wall_action}
\end{equation}
This linear phase lies at level $r(p-1)+1$ of the Clifford
hierarchy~\cite{Cui2017}.

Where this phase appears depends on the representative.
Since $t^ms^{-m}=h_m$, Eq.~\eqref{eq:wall_phase} is invariant
under the simultaneous redefinitions
\begin{equation}
    \alpha\mapsto\frac{\alpha}{\delta\lambda},
    \qquad
    \beta_i\mapsto\frac{\beta_i}{\lambda|_{K_i}},
    \label{eq:wall_rephasing}
\end{equation}
for any normalized $\lambda:G\to U(1)$. The $K_i$ intersect
pairwise only at the identity, so we may choose
$\lambda|_{K_i}=\beta_i$ on all three segments. The entire
logical phase then resides on the remaining triangle.

If $\alpha$ were a coboundary, we could equally set
$\alpha$ to unity, leaving only boundary characters.
This would contradict $U_{\mathrm{SPT}}\notin\mathcal B_r$.
Hence $[\alpha]\neq 0$. By Eq.~\eqref{eq:wall_action},
$U_{\mathrm{SPT}}$ has order $p$ modulo $\mathcal B_r$.
We next show that its coset generates the full quotient
$\mathcal W_r/\mathcal B_r$.

\textit{Lattice realization ---}%
Rotations along $K_1$ produce the desired logical phase
and an extra phase for each carry in addition modulo $p$.
Gates on adjacent edges cancel the extra phases.
Orient every edge of the triangular lattice from left to
right. For a triangle $f$, let $(a,i)$ and $(b,j)$ label
its left and right sloping edges, respectively.
The first register controls a phase on the second
[Fig.~\ref{fig:wall_layers}(a)],
\begin{equation}
\begin{aligned}
    P_f &= \sum_{i=0}^{p-1}\Pi_i\otimes D_i ,\\
    D_i|b,j\rangle &= \zeta^{b_{p-1-i}}|b,j\rangle .
\end{aligned}
\label{eq:physical_face}
\end{equation}
Here $\Pi_i$ projects onto the $\mathbb Z_p$ label $i$
of the first edge. We set $b_{p-1}=0$, so $D_0=I$.
Each boundary register is restricted to its subgroup.
In particular, if the right edge lies on the $K_2$ boundary,
then $(b,j)=s^j=(0,j)$ and $P_f=I$.
The single-edge gate on the $K_1$ segment $E_1$ is
$R_e|t^u\rangle=q^{-u}|t^u\rangle$ for $0\leq u<p$.

Let $F_\uparrow$ and $F_\downarrow$ denote the sets of
upward and downward triangles. We apply $U_1$ followed by
$U_2$,
\begin{equation}
    U_{\mathrm{phys}} =
    \underbrace{\left(\prod_{f\in F_\downarrow}P_f^\dagger\right)
                \left(\prod_{e\in E_1}R_e\right)}_{U_2}
    \underbrace{\left(\prod_{f\in F_\uparrow}P_f\right)}_{U_1}.
    \label{eq:wall_layers}
\end{equation}
Triangles of the same orientation share no edges, and the
downward triangles leave $E_1$ free for the rotations
[Fig.~\ref{fig:wall_layers}(b,c)]. For $L$ edges per side,
omitting the $L$ identity gates leaves $L(L-1)/2$ two-edge
gates in each layer and $L$ single-edge gates in $U_2$.
At fixed $p,r$, this circuit has depth at most two
when a diagonal gate on one edge register or two adjacent
registers counts as one operation.

\ifdefined\UseWallTikZ
  \input{fig2-layers.tex}
\else
  \begin{figure}[tb]
    \centering
    \includegraphics[width=\columnwidth]{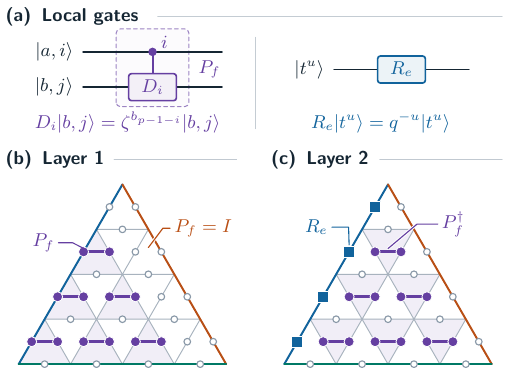}
    \caption{Physical circuit for the SPT wall.
    (a) The label $i$ coherently controls $D_i$ on the second
    edge. (b,c) Linked circles denote $P_f$ and $P_f^\dagger$,
    respectively. Squares denote $R_e$ on $K_1$. Open circles
    are idle. Gates on upward triangles with a $K_2$ edge
    are identities and have been omitted.}
    \label{fig:wall_layers}
  \end{figure}
\fi

\textit{Logical action ---}%
For a flat configuration $c$ in $|m\rangle_L$, write the
labels on $E_1$ as $t^{u_e}$, with $0\leq u_e,m<p$.
Their product is $t^m$, so
$\sum_{e\in E_1}u_e=m+p\,n(c)$.
The rotations alone contribute $q^{-m}\zeta^{-n(c)}$.
The integer $n(c)$ counts the carries and can vary within
a single logical basis state.

To evaluate the triangle gates, let $x_v$ be the holonomy
from the left corner $c_{31}$ to $v$. For an edge
$e=(v,w)$ with label $g_{vw}$, set
$\eta_{vw}=\alpha(x_v,g_{vw})$.

\ifdefined\WallPreviewBreak\WallPreviewBreak\fi
For vertices $0,1,2$ ordered left to right,
$g_{01}g_{12}=g_{02}$ and $x_1=x_0g_{01}$.
The cocycle identity gives
\begin{equation}
    \alpha(g_{01},g_{12})
    =\frac{\eta_{01}\eta_{12}}{\eta_{02}} .
    \label{eq:wall_telescoping}
\end{equation}
Each interior factor $\eta_{vw}$ cancels between the two
faces sharing the edge. On the $K_2$ segment $g_{vw}$
has zero $A$ component, while on the $K_3$ segment $x_v$
has zero $\mathbb Z_p$ component. Thus $\eta=1$ on both segments.
On $E_1$, the partial holonomy $x_v=t^k$ gives
$\eta_{vw}=\zeta^{\lfloor(k+u_e)/p\rfloor}$ for $0\le k<p$.
Each carry contributes one factor of $\zeta$, so
\begin{equation}
    U_{\mathrm{phys}}|c\rangle =
    \underbrace{\zeta^{n(c)}}_{\mathrm{triangles}}\,
    \underbrace{q^{-m}\zeta^{-n(c)}}_{E_1}|c\rangle
    =q^{-m}|c\rangle .
    \label{eq:carry_cancellation}
\end{equation}
No gate needs to compute $n(c)$. The phase depends only
on $m$, so the physical circuit preserves the code~space
and implements
\begin{equation}
    U_{\mathrm{phys}}|m\rangle_L
    =e^{-2\pi \ii m/p^{r+1}}|m\rangle_L .
    \label{eq:physical_wall_action}
\end{equation}

\textit{Exhaustion of the diagonal hierarchy ---}%
Let $W|m\rangle_L=\Phi(m)|m\rangle_L$ be the logical action
of any compatible SPT wall, with $\Phi(0)=1$. We first show
that the phase difference between adjacent logical states
is determined, up to a constant, by a character of $K_3$.

As above, absorb the counterterms into a cocycle $\gamma$
that is trivial on each $K_i$. Introduce the twisted group
algebra $e_g e_h=\gamma(g,h)e_{gh}$.
Equation~\eqref{eq:wall_phase}
and the group relation $sas^{-1}=\sigma a$ give, for $a\in A$,
\begin{equation}
    e_t^m e_s^{-m}=\Phi(m)e_{h_m},\qquad
    e_s e_a e_s^{-1}=\chi(a)e_{\sigma a}.
    \label{eq:wall_conjugation}
\end{equation}
Here $\chi$ is a character of $A$ because conjugation
preserves $e_a e_b=e_{a+b}$. Evaluating
$e_t(e_t^m e_s^{-m})e_s^{-1}$ using
$e_t=\Phi(1)e_{h_1}e_s$ and $h_{m+1}=h_1+\sigma h_m$ yields
\begin{equation}
    \frac{\Phi(m+1)}{\Phi(m)}=\Phi(1)\chi(h_m).
    \label{eq:wall_difference}
\end{equation}
In particular, if $X_L$ shifts $m$ to $m+1$, then
$X_L^\dagger W X_L W^\dagger$ can be implemented on the
$K_3$ boundary alone, up to a global phase.

Since $A$ has exponent $p^r$, raising
Eq.~\eqref{eq:wall_difference} to the $p^r$th power removes
$\chi(h_m)$. The remaining phase ratio is constant and,
by periodicity in $m$, is a $p$th root of unity. Hence
\begin{equation}
    W^{p^r}=Z_L^{-j}=(U_{\mathrm{SPT}}^j)^{p^r},
    \qquad 0\leq j<p ,
    \label{eq:wall_power}
\end{equation}
where $Z_L|m\rangle_L=e^{2\pi \ii m/p}|m\rangle_L$.
All relative phases of $W U_{\mathrm{SPT}}^{-j}$ are
therefore $p^r$th roots of unity, so
$W U_{\mathrm{SPT}}^{-j}\in\mathcal B_r$.
Conversely, any boundary gate can be stacked with
$U_{\mathrm{SPT}}^j$. The $p$ distinct powers of $Z_L$
thus distinguish exactly $p$ cosets,
\begin{equation}
    \mathcal W_r=\bigsqcup_{j=0}^{p-1}
    U_{\mathrm{SPT}}^j\mathcal B_r,\qquad
    \mathcal W_r/\mathcal B_r\simeq\mathbb Z_p .
    \label{eq:wall_cosets}
\end{equation}

Set $k=r(p-1)$. Since
$\mathcal B_r=\mathcal C_k^{\mathrm{diag}}$
and $U_{\mathrm{SPT}}\in\mathcal C_{k+1}^{\mathrm{diag}}$,
we have
$\mathcal W_r\subseteq\mathcal C_{k+1}^{\mathrm{diag}}$.
The latter group has $p^{k+1}=p|\mathcal B_r|$ elements
modulo global phases~\cite{Cui2017}. Thus
\begin{equation}
    \mathcal W_r=\mathcal C_{r(p-1)+1}^{\mathrm{diag}}
    \simeq \mathbb Z_{p^{r+1}}
    \times(\mathbb Z_{p^r})^{p-2}.
    \label{eq:diagonal_exhaustion}
\end{equation}
The two layers in Eq.~\eqref{eq:wall_layers} suffice for
the entire group. Since the local gates commute, we
implement $U_{\mathrm{SPT}}^j$ by multiplying each phase
angle by $j$ and apply the boundary character in parallel
on the idle $K_3$ edges. Varying $r$ thus realizes every
diagonal gate at any finite level of the Clifford hierarchy
for a single qudit of prime dimension.

\textit{Discussion and outlook ---}%
We have shown that two-dimensional quantum double
codes can realize the full diagonal Clifford
hierarchy for a single logical qudit of arbitrary
prime dimension. The cyclotomic structure enables
independent control of all logical relative phases
through a single gapped boundary, while an SPT
layer spanning the patch extends the accessible
hierarchy by precisely one level. Both mechanisms
admit geometrically local, constant-depth
implementations.

An intriguing feature of our construction is the
connection between the Clifford hierarchy and
the nilpotency of the gauge group.
The group $G_{p,r}$ has nilpotency class
$c=r(p-1)$ and is a $p$-group of maximal class~\cite{WuChengWang}. Consequently, the highest hierarchy
level accessible through compatible SPT-decorated
walls satisfies
\begin{equation}
    k_{\max}
    =\operatorname{cl}(G_{p,r})+1
    =\log_p |G_{p,r}|.
    \label{eq:nilpotency}
\end{equation}
Both the lower central series of a group and
the Clifford hierarchy admit recursive
descriptions in terms of commutators.
It is therefore natural to ask whether this
correspondence extends beyond the cyclotomic
family, and whether the nilpotency class of a
gauge group constrains the computational power
of its topological domain walls.

A complementary challenge is to realize logical
operations that change the computational basis.
In particular, the logical Fourier transform
cannot be generated by the diagonal gates
constructed here together with logical Pauli
operators. Reference~\cite{WuChengWang} determines which Clifford gates
are generated by these operations together with the gates induced by
automorphisms of $G_{p,r}$, and shows that the Fourier transform is
not among them.

More broadly, the cyclotomic construction provides a unified framework for a family of quantum double models, encompassing the dihedral $2$-groups, including $D_4$, and the finite Heisenberg group $\mathrm{Heis} (\mathbb{F}_3)$, and gives much more information than these quantum doubles. It would be interesting to investigate how the cyclotomic structure constrains anyon condensation, invertible domain walls, and the resulting logical gate sets across this family.

The gapped boundary conditions chosen in Fig.~\ref{fig:encoding}
are of the \emph{anyon-condensation} type
\cite{Beigi:2010htr-1006.5479, Bais:2008ni-0808.0627,
Kitaev:2011-1104.5047, Kong:2013-1307.8244,
Lan:2014uaa-1408.6514, Burnell:2017-1706.04940},
which admit a physical interpretation in terms of
\emph{gauge-symmetry breaking}
(e.g., via the Anderson--Higgs mechanism).
In contrast, there also exist gapped boundaries of the
\emph{gauge-symmetry-extension} type
\cite{Wang:2020yma-2002.12932},
which can be realized through the
generic \emph{symmetry-extension construction}
\cite{Wang:2017loc-1705.06728}.
It would be illuminating to explore analogous applications
of gauge-symmetry-extension boundaries to quantum information
and quantum computation, particularly in the constructions of
novel topological quantum codes and new fault-tolerant logical gates.

%\emph{Acknowledgments ---}%

%\section*{AI Use Disclosure}

\section*{Acknowledgment}

We thank Rui Peng for many valuable discussions during the early stages of this work, particularly on the qutrit construction and the role of boundary characters.
We thank Alison Warman and Sakura Schafer-Nameki for their encouragement and enlightening discussions. 
X.C. thanks the London Institute for Mathematical Sciences (LIMS) for its hospitality during the summer of 2026, when part of this work was carried out. J.W. is a LIMS Fellow supported by the LIMS and the Ben Delo Fellowship.

During the course of this work, the authors have benefited from applying OpenAI ChatGPT models for scientific discussions and assistance with calculations. 
The construction and the results of this Letter are based on research notes independently written by H.W., which form part of H.W.'s Ph.D. thesis~\cite{WuThesis}.

\emph{Author contributions ---}%

H.W. conceived the cyclotomic construction, including the
three-boundary encoding and the SPT-decorated walls with their
boundary trivializations, and derived the results on the logical
Pauli operators, the logical gates, the SPT cocycle, the
classification of compatible bulk classes, and the lattice circuit.
These results were documented in research notes that form part
of H.W.'s Ph.D. thesis~\cite{WuThesis} and are presented in full in
Ref.~\cite{WuChengWang}.

X.C. established the code distance $d=L$ of the regular triangular
patch (Sec.~S2 of the Supplemental Material), adapted the
construction to the triangular lattice, and identified the gauge
choice for the SPT cocycle used in Sec.~S3. X.C. recast the
construction of H.W.'s notes in the physical language of boundary
holonomies and SPT-decorated domain walls used in this Letter,
checked the logical-gate derivations, and led the writing of the
Letter and the Supplemental Material.

J.W. initiated the research direction of extending the Clifford hierarchy construction from qubits to qudits, proposed generalizing the previous quantum double model to arbitrary prime-dimensional qudits, and advised on the overall scientific motivations and directions of the project. J.W. also emphasized and developed the physical interpretations of the results.

All authors discussed the results and approved
the manuscript.

\bibliography{cyclotomic_prl}

% ======================= Supplemental Material =======================
% Paste this block between the bibliography and the end of the document.
\clearpage
\onecolumngrid
\begingroup
\edef\smSavedEquation{\arabic{equation}}
\setcounter{equation}{0}
\renewcommand{\theequation}{S\arabic{equation}}
\renewcommand{\theHequation}{supplement.\arabic{equation}}
\pdfbookmark[0]{Supplemental Material}{supplement}
\newcommand{\smHeading}[1]{\par\smallskip\noindent\textit{#1.}\enspace}
\setlength{\emergencystretch}{1.5em}
\setlength{\parskip}{1pt plus 0.5pt minus 0.5pt}
\setlength{\abovedisplayskip}{7pt plus 2pt minus 2pt}
\setlength{\belowdisplayskip}{7pt plus 2pt minus 2pt}
\setlength{\abovedisplayshortskip}{3pt plus 2pt}
\setlength{\belowdisplayshortskip}{5pt plus 2pt minus 2pt}
\raggedbottom

\begin{center}
  {\large\bfseries Supplemental Material for\par}
  \vspace{3pt}
  {\large\bfseries The Full Diagonal Clifford Hierarchy for Any Prime-Dimensional Qudit from Cyclotomic Quantum Double Codes\par}
\end{center}

\section*{S1. Ground space and logical Pauli operators}\label{smsec:1}

We use the orientations of Fig.~\ref{fig:encoding}(b) of the Letter. The paths $E_1$, $E_2$, and $E_3$ run from $c_{31}$ to $c_{12}$,
from $c_{12}$ to $c_{23}$, and from $c_{31}$ to $c_{23}$, respectively. Set $M=p^r$, $R=\ZZ/M\ZZ$,
$A=R[x]/(\Phi_p(x))$, and $G=A\rtimes_\sigma\ZZ_p$, with $\sigma=[x]$. We identify $a\in A$ with $(a,0)\in G$.
We write $1_G=(0,0)$ for the group identity and $1_A$ or $1$ for the ring unit. Thus $ts^{-1}=(1_A,0)$ for
$t=(1,1)$ and $s=(0,1)$. The boundary subgroups are $K_1=\langle t\rangle$, $K_2=\langle s\rangle$, and $K_3=A$.

\smHeading{Local constraints}
The allowed group $H_v$ of vertex transformations is $G$ at an interior vertex, $K_i$ at an open vertex of $E_i$,
and $K_i\cap K_j=\{1_G\}$ at $c_{ij}$. A transformation $T_v(k)$ multiplies an outgoing label by $k$ on the left
and an incoming label by $k^{-1}$ on the right. The checks in Eq.~\eqref{eq:Hamiltonian} are
\begin{equation}
 A_v=\frac{1}{|H_v|}\sum_{k\in H_v}T_v(k),\qquad
 B_f|g\rangle=\mathbf{1}\!\left[
   \prod_{e\in\partial f}^{\longrightarrow}g_e^{\epsilon_{fe}}=1_G
 \right]|g\rangle.
 \label{sm:checks}
\end{equation}
Here $\epsilon_{fe}=1$ if the traversal of the face follows the orientation of $e$ and $-1$ otherwise. Left and right multiplication
on a shared edge commute, and a change of base point or a vertex transformation preserves trivial face holonomy.
The checks are therefore commuting projectors, with $A_v=I$ at each corner.

\smHeading{Flat configurations}
For a flat connection define $x_v$ as the holonomy from $c_{31}$ to $v$. Simple connectivity makes $x_v$
path independent and gives $g_{vw}=x_v^{-1}x_w$. If $g_1=t^m$ and $g_2=s^n$, projection of $g_1g_2\in A$
onto $\ZZ_p$ gives $n=-m$. The three fixed potentials and the independent choices at all other vertices are
\begin{equation}
 (x_{c_{31}},x_{c_{12}},x_{c_{23}})=(1_G,t^m,h_m),
 \qquad
 x_v\in
 \begin{cases}
   G & \text{in the interior},\\
   K_1 & \text{on open }E_1,\\
   t^m K_2=h_m K_2 & \text{on open }E_2,\\
   A & \text{on open }E_3,
 \end{cases}
 \qquad h_m=t^ms^{-m}=\sum_{j=0}^{m-1}\sigma^j .
 \label{sm:potentials}
\end{equation}
Conversely, every such choice gives an allowed flat configuration. Fixing $x_{c_{31}}$ removes the common left
multiplication of all potentials. The action $x_v\mapsto x_vk^{-1}$ is transitive on each allowed set.
There is thus one orbit $\mathcal O_m$ per $m$, of size $|G|^{N_{\mathrm{int}}}\prod_i|K_i|^{N_i}$, where $N_i$ counts
the open vertices of $E_i$ and $N_{\mathrm{int}}$ counts interior vertices. Invariance under the vertex groups fixes
one normalized equal-weight vector $|m\rangle_L$ per orbit, as in Eq.~\eqref{eq:logical_basis}.

\smHeading{A physical Pauli frame}
With $\omega=e^{2\pi \ii/p}$, the product of rotations $|t^u\rangle\mapsto\omega^u|t^u\rangle$
on $E_1$ realizes $Z_L|m\rangle_L=\omega^m|m\rangle_L$. For a shift, choose the following fixed endpoint
multipliers to define a permutation on each edge.
\begin{equation}
 z_v=\begin{cases}
    t^{-1} & v=c_{31},\\
    s^{-1} & v\in E_3\setminus\{c_{31}\},\\
    1_G & \text{otherwise},
 \end{cases}
 \qquad
 |g_{vw}\rangle\longmapsto|z_v^{-1}g_{vw}z_w\rangle.
 \label{sm:shift}
\end{equation}
On the first base edge the map sends $a$ to $tas^{-1}=1+\sigma a$ and on the other base edges it sends $a$
to $\sigma a$. The sloping boundary edges stay in their respective cyclic subgroups. In terms of potentials the map
is $x_v\mapsto t x_v z_v$, which preserves the root and sends the corner triple to $(1_G,t^{m+1},h_{m+1})$.
It is a bijection $\mathcal O_m\to\mathcal O_{m+1}$, including $m=p-1$. Thus $X_L|m\rangle_L=|m+1\rangle_L$
and $Z_LX_L=\omega X_LZ_L$. Only edges incident on the base are acted upon.

\smHeading{The junction in Fig.~\ref{fig:encoding}(c)}
For the untwisted subgroup boundary of Beigi, Shor, and Whalen~\cite{Beigi:2010htr-1006.5479}, the degree-$g$ component of the condensate
has a basis indexed by cosets $uK$ with $u^{-1}gu\in K$. The centralizer $C_G(g)$ permutes this set.
For $g\in K$ the set contains $K$, and summing a permutation orbit gives a nonzero invariant vector.
Hence the pure flux $([g],\mathbf{1})$ has a vacuum termination channel. Similarly, the degree-$g_3$ component
of $([g_1],\mathbf{1})\otimes([g_2],\mathbf{1})$ has a basis of pairs $(u,v)\in[g_1]\times[g_2]$ with $uv=g_3$.
The sum over the simultaneous $C_G(g_3)$-conjugation orbit of $(g_1,g_2)$ gives the required pure-flux channel.
This argument establishes the existence of the channels in the figure. The orbit count above fixes the logical
dimension independently of their multiplicities.

\clearpage
\section*{S2. Code distance on a regular triangular patch}\label{smsec:2}

On the regular triangular patch of Fig.~\ref{fig:wall_layers}, the rotations implementing
$Z_L$ fit in a single layer and act on all $L$ edges of $E_1$.
We show that this support is minimal. Every error on fewer than $L$ edges is detectable,
even if its support is disconnected or includes edges at a corner. Thus the code distance is
\begin{equation}
 d=\min\bigl\{|\operatorname{supp}O|:\ P O P\notin\mathbb C P\bigr\}=L .
 \label{sm:distance}
\end{equation}
Here $P$ projects onto the code space, and each edge register contributes one unit
of weight, regardless of its dimension. The representative of $Z_L$ gives $d\leq L$.

The key observation is that \emph{the strip of edges incident on any one side
supports both $X_L$ and $Z_L$}. A connected error on fewer than $L$ edges
must miss one such strip. It therefore commutes with both logical Paulis on that
strip, forcing its projection onto the code space to be a scalar.

\smHeading{Why a small connected error misses a side}
Let $R_i$ consist of all edges with at least one endpoint on $E_i$.
Consider a set $F$ of $w$ edges connected through shared vertices. Give each vertex
integer barycentric coordinates $n_i\geq0$ with $\sum_i n_i=L$ and $n_i=0$ on $E_i$.
Let $a_i$ be the minimum of $n_i$ over all endpoints in $F$. Starting at one vertex,
add the edges of $F$ in a connected order. The sum of the three minima starts at $L$.
Each lattice step transfers one unit between two coordinates, so each added edge lowers
this sum by at most one. Thus
\begin{equation}
 a_1+a_2+a_3\geq L-w .
 \label{sm:triangle}
\end{equation}
If $w<L$, some $a_i>0$. No vertex of $F$ lies on that side, so $F\cap R_i=\varnothing$.

\smHeading{An error away from $R_i$ cannot mix logical sectors}
The holonomy of $E_i$ is $t^m$, $s^{-m}$, or $h_m$ for $i=1,2,3$, respectively.
Each determines $m$ uniquely, so a diagonal operator on $E_i$ can apply the phase
$\omega^m$ and hence realize $Z_L$. Any operator $O_F$ supported away from $R_i$
commutes with this representative. Its off-diagonal logical matrix elements vanish,
\begin{equation}
 {}_L\!\langle n|O_F|m\rangle_L=0\qquad (m\ne n).
 \label{sm:offdiag}
\end{equation}

\smHeading{An error away from $R_i$ cannot distinguish logical sectors}
We now realize $X_L$ on the same strip. For $n=m+1\bmod p$, we construct a bijection
$\mathcal O_m\to\mathcal O_n$ that changes only labels in $R_i$.
At every vertex off $E_i$, replace the potential $x_v$ of Eq.~\eqref{sm:potentials}
by $b_i x_v$, where
\begin{equation}
 b_1=h_n h_m^{-1},\qquad b_2=1_G,\qquad b_3=t^{\,n-m}.
 \label{sm:change}
\end{equation}
For $i=1$, left multiplication by $h_n h_m^{-1}=h_n-h_m\in A$ preserves $A$ and maps
$h_mK_2$ to $h_nK_2$. For $i=2$, the allowed sets off $E_2$ are independent of $m$.
For $i=3$, left multiplication by $t^{n-m}$ preserves $K_1$ and maps $t^mK_2$
to $t^nK_2$. These maps also send the opposite corner to its required value.
On $E_i$, set the two corner potentials to their sector-$n$ values from Eq.~\eqref{sm:potentials}.
At its open vertices leave the potentials unchanged for $i=1,3$ and send
$t^m s^k$ to $t^n s^k$ for $i=2$. Every edge outside $R_i$ retains its label
because $(b_i x_v)^{-1}(b_i x_w)=x_v^{-1}x_w$.

The new strip labels depend only on the old strip labels.
The side holonomy fixes $m$, which fixes the potential at either end of $E_i$.
Propagating along the side and then across its incident edges recovers every potential
needed for the update. Exchanging $m$ and $n$ in these formulas gives the inverse
on sector $n$. The update thus permutes the strip configurations that
occur in the code. Extending it by the identity on all other strip configurations
gives a unitary on $R_i$ that maps $|m\rangle_L$ to $|m+1\rangle_L$.
Only its support matters here. The permutation need not have constant depth.
Since $O_F$ commutes with this unitary, \({}_L\!\langle m|O_F|m\rangle_L\) is independent of $m$.
Together with Eq.~\eqref{sm:offdiag}, this gives $P O_F P=c(O_F)P$.

\smHeading{Disconnected errors}
Separated components may collectively meet all three sides. However, each vertex
or triangular face check meets at most one component, since any two edges of a
triangle share a vertex. For a product of operators $O_j$ on the individual
components, let $P_j$ be the product of checks meeting component $j$.
All other checks commute with $O_j$, so $P_j O_j P=P O_j P=c(O_j)P$ when the total
weight is below $L$. Since $P_j$ commutes with every $O_i$ for $i\ne j$, we obtain
\begin{equation}
 P O_1\cdots O_b P=P O_1\cdots O_{b-1}P_b O_b P
 =c(O_b)P O_1\cdots O_{b-1}P
 =\Bigl(\prod_{j=1}^b c(O_j)\Bigr)P .
 \label{sm:components}
\end{equation}
Products span all operators on the support. Hence every error of weight below $L$
is detectable, and the logical $Z_L$ on one full side attains the minimum weight.

% The extension is only used to construct a cocycle on G.
\clearpage
\section*{S3. Boundary gates and the SPT cocycle from a central extension}\label{smsec:3}

\smHeading{Boundary characters}
Set $M=p^r$ and $\zeta=e^{2\pi \ii/M}$. For $\alpha=1$ the boundary condition
$\delta\beta_i=1$ says that each $\beta_i$ is a character. Taking $\beta_1=\beta_2=1$
and $\beta_3=\chi$ in Eq.~\eqref{eq:wall_phase} gives
$B_\chi|m\rangle_L=\chi(h_m)|m\rangle_L$, where $h_m=\sum_{k=0}^{m-1}\sigma^k$.
Since $h_{k+1}-h_k=\sigma^k$ and $h_0=0$, the elements $h_1,\ldots,h_{p-1}$ form an
$R$-basis of $K_3=A\simeq R^{p-1}$. Thus $\chi$ independently assigns an $M$th root of unity
to each nonzero $h_m$. Characters on $K_1$ and $K_2$ add only $p$th roots, already available on
$K_3$. Modulo global phases, these gates form $\mathcal B_r=\mathcal C_{r(p-1)}^{\mathrm{diag}}$~\cite{WuThesis}.

For $a=\sum_{k=0}^{p-2}a_k\sigma^k$ write $S(a)=\sum_{k=0}^{p-2}a_k$.
Since $S(h_m)=m$, the characters $\chi_u(a)=\zeta^{uS(a)}$ give the linear phases $\zeta^{um}$.
In particular, $\chi_V=\chi_{-1}$ gives $V|m\rangle_L=\zeta^{-m}|m\rangle_L$.
This gate has no $p$th root in $\mathcal B_r$. If $B_\chi^p=V$, then
$V^{M/p}=B_\chi^M=I$, whereas $V$ has order $M$.

\smHeading{Lifting the relation $t^p=1_G$}
In $G$, the relation $t^p=1_G$ follows from $1+\sigma+\cdots+\sigma^{p-1}=0$.
To keep track of this sum before setting it to zero, introduce
\begin{equation}
 \widetilde A=R[y]/(y^p-1),\qquad
 N=1+y+\cdots+y^{p-1},\qquad
 \widetilde G=\widetilde A\rtimes_y\ZZ_p .
 \label{sm:lift}
\end{equation}
The kernel of $f(y)\mapsto f(\sigma)$ is the ideal $(N)=RN$, since $yN=N$.
The cyclic shift fixes this ideal pointwise. Thus $\pi(f,i)=(f(\sigma),i)$ gives a central
extension with kernel $\Delta=\{(dN,0):d\in R\}\simeq(R,+)$,
\begin{equation}
 1\longrightarrow\Delta\longrightarrow\widetilde G
 \xrightarrow{\ \pi\ }G\longrightarrow 1,\qquad
 \widetilde t=(1,1)\in\widetilde G,\qquad \widetilde t^{\,p}=(N,0).
 \label{sm:extension}
\end{equation}
We use $\widetilde G$ only to construct a cocycle. The physical gauge group remains $G$.

\smHeading{The factor set}
Each coset of $RN$ has a unique representative with zero $y^{p-1}$ coefficient.
Choosing $\widetilde a=\sum_{k=0}^{p-2}a_ky^k$ defines a section
$\ell(a,i)=(\widetilde a,i)$ with $\pi\circ\ell=\mathrm{id}_G$.
For $g=(a,i)$ and $h=(b,j)$, set $b_{p-1}=0$ and take $0\leq i<p$.
The shift by $i$ moves $b_{p-1-i}$ into the last position.
Subtracting this coefficient times $N$ restores the chosen representative without changing its image in $A$,
\[
 \widetilde{a+\sigma^i b}=\widetilde a+y^i\widetilde b-b_{p-1-i}N .
\]
The difference between multiplying the lifts and lifting the product is therefore
\begin{equation}
 \ell(g)\ell(h)=(c(g,h)N,0)\ell(gh),\qquad
 c(g,h)=b_{p-1-i},\qquad \alpha(g,h)=\zeta^{c(g,h)} .
 \label{sm:factor}
\end{equation}
Comparing the central factors in $(\ell(g)\ell(h))\ell(k)=\ell(g)(\ell(h)\ell(k))$ gives
$c(g,h)+c(gh,k)=c(h,k)+c(g,hk)$ in $R$. Applying the character $(dN,0)\mapsto\zeta^d$
therefore gives the normalized 2-cocycle of Eq.~\eqref{eq:wall_cocycle}.

\smHeading{A single carry on $K_1$}
For $0\leq m<p$ the lift of $h_m$ is $\sum_{k=0}^{m-1}y^k$, so $\ell(t^m)=\widetilde t^{\,m}$.
Thus for $0\leq m,n<p$ the product of the lifts contributes $(N,0)$ exactly when $m+n\geq p$.
With $[\,\cdot\,]_p$ denoting the least nonnegative residue and $q=e^{2\pi \ii/(pM)}$, we obtain
\begin{equation}
 \alpha(t^m,t^n)=\zeta^{\lfloor(m+n)/p\rfloor}
 =\frac{q^m q^n}{q^{[m+n]_p}},\qquad
 \beta_1(t^m)=q^m,\qquad \beta_2=\beta_3=1 .
 \label{sm:splittings}
\end{equation}
On $K_2$ we have $b=0$, and on $K_3$ we have $i=0$, so both restrictions are trivial.
On $K_1$ the pairs $(t^m,t)$ give exactly one carry as $m$ runs from $0$ to $p-1$.
Multiplying the compatibility equations thus forces $\beta_1(t)^p=\zeta$.
Since $\alpha(t^m,s^{-m})=1$, the phase in Eq.~\eqref{eq:wall_phase} is
$\beta_1(t^m)^{-1}=q^{-m}$. Raising all cochains to an integer power $u$ gives $q^{-um}$.

Normalization fixes $\alpha(1_G,g)=\alpha(g,1_G)=1$, yet $\alpha(t,t^{-1})=\zeta$.
The cocycle identity gives $\alpha(g,g^{-1})=\alpha(g^{-1},g)$, so we can choose a normalized
cochain $\nu$ with $\nu(g)\nu(g^{-1})=\alpha(g,g^{-1})$ on each inverse pair.
Rephasing both $\alpha$ and the $\beta_i$ by Eq.~\eqref{eq:wall_rephasing} with $\lambda=\nu$
then sets all inverse-pair phases to unity without changing the gate.

\smHeading{Order of the bulk class}
The cyclic shift preserves the sum of the $p$ coefficients. Subtracting $c(g,h)N$
reduces this sum by $p\,c(g,h)$, so
\begin{equation}
 S(a)+S(b)-S(a+\sigma^i b)=p\,c(g,h),\qquad
 \lambda(a,i)=\zeta^{S(a)},\qquad \alpha^p=\delta\lambda .
 \label{sm:bulkorder}
\end{equation}
To see that $[\alpha]$ is nontrivial, take $a_*=p^{r-1}(\sigma-1)^{p-2}$.
Since $\Phi_p(x)\equiv(x-1)^{p-1}\pmod p$, we have $(\sigma-1)a_*=0$, so $s$ and $a_*$
commute. The coefficient of $\sigma^{p-2}$ in $a_*$ is $p^{r-1}$, giving
\begin{equation}
 \frac{\alpha(s,a_*)}{\alpha(a_*,s)}=\zeta^{p^{r-1}}=\omega\neq1 .
 \label{sm:commuting}
\end{equation}
Every coboundary is symmetric on commuting pairs. Hence $[\alpha]$ has order exactly $p$.
Finally, $\lambda(t^m)=\zeta^m=\beta_1(t^m)^p$ and $\lambda(s^n)=1$.
Removing $\delta\lambda$ from $p$ stacked layers leaves precisely the original boundary character,
\begin{equation}
 (\alpha^p,\beta_1^p,\beta_2^p,\beta_3^p)
 \ \longmapsto\ (1,1,1,\chi_V),\qquad
 \chi_V(a)=\zeta^{-S(a)},\qquad U_{\mathrm{SPT}}^p=V .
 \label{sm:residual}
\end{equation}

% Evaluate the wall for arbitrary compatible data, then specialize.
\clearpage
\section*{S4. Logical action of a wall on a triangulated disk}\label{smsec:4}

Consider a normalized 2-cocycle $\alpha$ with $\delta\beta_i=\alpha|_{K_i\times K_i}$. We keep the same group
labels on the two sides of the wall. The cochains $\beta_i$ specify its termination on the three segments.
The boundary Hamiltonians themselves have trivial cocycles. All statements about walls below refer to this
choice of gluing.

\smHeading{Orientation and gauge invariance}
Order the vertices of each triangle from left to right. Write $\epsilon_f=+1$ on upward triangles and $-1$ on
downward triangles. With all edges pointing to the right, the induced boundary is $E_1+E_2-E_3$.
For $\epsilon_1=\epsilon_2=1$ and $\epsilon_3=-1$ the circuit multiplies a configuration by
\begin{equation}
 \mathcal U_{\alpha,\beta}(g)=
 \prod_{f=(012)}\alpha(g_{01},g_{12})^{\epsilon_f}
 \prod_{i=1}^3\prod_{e\in E_i}\beta_i(g_e)^{-\epsilon_i}.
 \label{sm:wall}
\end{equation}
On a flat configuration, let $\eta_{vw}=\alpha(x_v,g_{vw})$. Using $x_1=x_0g_{01}$ and
$g_{02}=g_{01}g_{12}$, the cocycle identity for $(x_0,g_{01},g_{12})$ gives
$\alpha(g_{01},g_{12})=\eta_{01}\eta_{12}/\eta_{02}$. Internal $\eta$ factors cancel in pairs.

On $E_i$ with initial potential $x$, write its edge labels as $k_1,\ldots,k_l\in K_i$ and set
$u_0=1_G$ and $u_j=k_1\cdots k_j$. The cocycle identity and the boundary condition give
\begin{equation}
 \begin{aligned}
 \prod_{j=1}^{l}\alpha(xu_{j-1},k_j)
  &=\prod_{j=1}^{l}
      \frac{\alpha(x,u_j)}{\alpha(x,u_{j-1})}\,\alpha(u_{j-1},k_j)\\
  &=\alpha(x,u_l)\,\frac{\prod_{j=1}^{l}\beta_i(k_j)}{\beta_i(u_l)} .
 \end{aligned}
 \label{sm:telescope}
\end{equation}
The edge factors cancel all single-edge cochains. Inserting the initial potentials $1_G,t^m,1_G$ on the three paths
reproduces Eq.~\eqref{eq:wall_phase} throughout $\mathcal O_m$,
\begin{equation}
 \Phi(m)=\frac{\alpha(t^m,s^{-m})\,\beta_3(h_m)}
                  {\beta_1(t^m)\,\beta_2(s^{-m})}.
 \label{sm:phase}
\end{equation}
Hence every compatible wall preserves the code. The circuit acts on the entire edge Hilbert space, while the reduction to Eq.~\eqref{sm:phase} uses flatness.

\smHeading{Dependence on the boundary data}
For any normalized $\lambda:G\to U(1)$ the simultaneous change
\begin{equation}
 \alpha\longmapsto\alpha/\delta\lambda,\qquad
 \beta_i\longmapsto\beta_i/\lambda|_{K_i}
 \label{sm:gauge}
\end{equation}
leaves Eq.~\eqref{sm:phase} invariant, since $t^ms^{-m}=h_m$. At fixed $\alpha$, changing the trivializations
by three characters $\nu_i$ instead multiplies the phase by
$\nu_3(h_m)/[\nu_1(t^m)\nu_2(s^{-m})]$. When $\alpha=1$ there is no residual bulk phase to cancel.
Taking every $\beta_i=1$ gives the identity, while the other choices implement allowed boundary operations.

\smHeading{Specifying a boundary gate}
Write $B_\chi|m\rangle_L=\chi(h_m)|m\rangle_L$. Since $h_{k+1}-h_k=\sigma^k$, the character yielding prescribed
phases $\zeta^{d_m}$, with $d_0=0$ and $d_m\in R$, is
\begin{equation}
 \chi_d\!\left(\sum_{k=0}^{p-2}b_k\sigma^k\right)
 =\zeta^{\sum_{k=0}^{p-2}(d_{k+1}-d_k)b_k}.
 \label{sm:compile}
\end{equation}
The exponent telescopes on $h_m$. This realizes every normalized diagonal gate with $M$th-root entries on $E_3$
alone. Characters on $E_1$ and $E_2$ contribute only $p$th roots and hence give no further gates.

\smHeading{The carry circuit}
For Eq.~\eqref{sm:factor}, $\alpha(t^m,s^{-m})=1$, so Eq.~\eqref{sm:phase} gives $\Phi(m)=q^{-m}$.
More explicitly, write the $E_1$ labels as $t^{u_e}$ with $0\leq u_e<p$ and $\sum_e u_e=m+pn$.
Equation~\eqref{sm:telescope} assigns $\zeta^n$ to the product of all face gates. The rotations on $E_1$ give
$q^{-m}\zeta^{-n}$. Their product is independent of the number of carries $n$, which can vary within a single orbit.

Of the $L(L+1)/2$ upward triangles in Eq.~\eqref{eq:wall_layers}, the $L$ adjacent to $E_2$ give identity gates since the second argument
has zero $A$ component. The remaining gates use disjoint pairs of sloping edges. The $L(L-1)/2$ downward
triangles give a second layer of inverse gates and leave $E_1$ free for the rotations. Multiplying all angles by $j$
and applying $\chi$ on the idle base edges realizes $U_{\mathrm{SPT}}^j B_\chi$ in at most two layers. This counts gates on one
edge register or two adjacent registers. Compiling a bulk register into $r(p-1)+1$ elementary $p$-level systems
can introduce a depth dependence on $p,r$.

% Distinguish cohomology classes, choices of trivialization and logical gates.
\clearpage
\section*{S5. Compatible bulk classes and the logical quotient}\label{smsec:5}

We derive the quotient in Eq.~\eqref{eq:wall_cosets} from group cohomology and relate it to the phase difference in Eq.~\eqref{eq:wall_difference}. Let $\alpha_0$ denote the specific carry cocycle of Eq.~\eqref{sm:factor}. For the three
subgroups in \hyperref[smsec:1]{Sec.~S1} the compatible bulk classes form the group
\begin{equation}
 \mathcal K=\ker\!\left[
 H^2(G,U(1))\xrightarrow{\ \mathrm{res}\ }
 \prod_{i=1}^3 H^2(K_i,U(1))\right]
 =\langle[\alpha_0]\rangle\simeq\ZZ_p .
 \label{sm:kernel}
\end{equation}
Here $\mathrm{res}$ restricts a bulk class to the three boundary subgroups. Classes outside this kernel do not admit all three trivializations.

\smHeading{A bound from conjugation}
Choose any compatible data $(\alpha,\beta_1,\beta_2,\beta_3)$. The subgroups intersect pairwise only at
$1_G$, and $\beta_i(1_G)=1$. Thus we can extend the three $\beta_i$ to a single function $\lambda:G\to U(1)$.
Equation~\eqref{sm:gauge} gives a representative $\gamma=\alpha/\delta\lambda$ identically one on each
$K_i\times K_i$, with all boundary cochains equal to one. Write $e_g e_h=\gamma(g,h)e_{gh}$.
In this algebra $e_a e_b=e_{a+b}$ for $a,b\in A$ and $e_s^p=e_t^p=e_{1_G}$. Conjugation defines a character
$\chi\in\widehat A=\operatorname{Hom}(A,U(1))$ by
\begin{equation}
 e_s e_a e_s^{-1}=\chi(a)e_{\sigma a}.
 \label{sm:conjugation}
\end{equation}
Indeed conjugation respects multiplication in $A$. The homogeneous basis $f_{(a,i)}=e_a e_s^i$ differs from
$e_{(a,i)}$ only by phases, and $\chi$ determines its multiplication law.
\begin{equation}
 f_{(a,i)}f_{(b,j)}
 =\left[\prod_{k=0}^{i-1}\chi(\sigma^k b)\right] f_{(a+\sigma^i b,[i+j]_p)} .
 \label{sm:factor-chi}
\end{equation}
The empty product is one. The relation $\sum_{k=0}^{p-1}\sigma^k b=0$ makes the factor periodic in $i$.

Changing the splitting on $A$ by $e_a\mapsto\nu(a)e_a$ with $\nu\in\widehat A$ sends $\chi$ to
$\chi\,\nu/(\nu\circ\sigma)$. Rephasing the lift of $s$ has no effect. Thus the coset of $\chi$ in
$\widehat A/\{\nu/(\nu\circ\sigma):\nu\in\widehat A\}$ depends only on the bulk class. Two classes with the same
coset can be given identical multiplication laws by Eq.~\eqref{sm:factor-chi}, so this assignment is injective.
For a finite abelian group the cokernel of an endomorphism has the same size as its kernel. Here the kernel consists of
the $\sigma$-invariant characters, dual to
\begin{equation}
 A/(\sigma-1)A\simeq R/(\Phi_p(1))=R/(p)\simeq\ZZ_p .
 \label{sm:coinvariants}
\end{equation}
This gives $|\mathcal K|\leq p$. The commuting-pair test in Eq.~\eqref{sm:commuting} attains the bound.

\smHeading{Logical cosets}
Sending $[\alpha]$ to its logical gate modulo $\mathcal B_r$ is well defined by \hyperref[smsec:4]{Sec.~S4} and surjective by construction.
The generator $[\alpha_0]$ gives $U_{\mathrm{SPT}}|m\rangle_L=q^{-m}|m\rangle_L$. Its $p$th power is in $\mathcal B_r$, whereas
its eigenvalue ratio $q^{-1}$ has order $pM$. Hence the map is an isomorphism and, modulo global phases,
\begin{equation}
 \mathcal W_r=\bigsqcup_{j=0}^{p-1}U_{\mathrm{SPT}}^j\,\mathcal B_r,\qquad
 \mathcal K\simeq\mathcal W_r/\mathcal B_r\simeq\ZZ_p,\qquad
 W\in U_{\mathrm{SPT}}^j\,\mathcal B_r\ \Longleftrightarrow\ W^M=Z_L^{-j}
 \quad (W\in\mathcal W_r).
 \label{sm:cosets}
\end{equation}

\smHeading{The phase difference}
In the basis $e_g$, Eq.~\eqref{sm:phase} gives $e_t^m e_s^{-m}=\Phi(m)e_{h_m}$.
Multiplying by $e_t=\Phi(1)e_{h_1}e_s$ on the left and $e_s^{-1}$ on the right, then using
$h_{m+1}=1+\sigma h_m$, gives
\begin{equation}
 \Phi(m+1)=\Phi(1)\Phi(m)\chi(h_m),\qquad
 X_L^\dagger WX_L W^\dagger=\Phi(1)B_\chi .
 \label{sm:diff}
\end{equation}
The identity includes the step $p-1\to0$. Thus the same conjugation character that detects the bulk class
modulo changes of splitting also describes the first logical difference of the wall.

\smHeading{Testing and synthesizing a target}
Consider $D=\operatorname{diag}(q^{F_0},\ldots,q^{F_{p-1}})$ with $F_0=0$ and $F_m\in\ZZ/(pM)\ZZ$.
Set $j=[-F_1]_p$. By Eq.~\eqref{sm:cosets},
\begin{equation}
 D\in\mathcal W_r\ \Longleftrightarrow\
 F_m\equiv-jm\pmod p\ \text{for every }m.
 \label{sm:residue}
\end{equation}
When the test succeeds, set $d_m=(F_m+jm)/p\bmod M$. The character in Eq.~\eqref{sm:compile} then gives
$D=U_{\mathrm{SPT}}^j B_{\chi_d}$.
Equivalently $F_1$ is arbitrary modulo $pM$, while each $F_m-mF_1$ for $2\leq m<p$ is independently
a multiple of $p$ modulo $pM$. Thus $\mathcal W_r\simeq\ZZ_{pM}\times(\ZZ_M)^{p-2}$.

\par
\setcounter{equation}{\smSavedEquation}
\endgroup
% ===================== End of Supplemental Material =====================

\end{document}